# Effects of Rotor Speed Modulation on Hydraulic Performance and Internal Flow Structures in a Centrifugal Left Ventricular Assist Device

Siquan Huo, Zhongqiyu Shi, Linfei Wang, Huang Chen[*]

Department of Mechanical Engineering, University of Nevada, Las Vegas, NV, USA

*Corresponding author: huang.chen@unlv.edu

## Abstract

Rotor speed modulation has been introduced in centrifugal left ventricular assist devices (LVADs) to generate pulsatile flow. However, its effects on local flow and wall shear stress (WSS) remain unclear. This study investigated the hydraulic performance and internal flow of a centrifugal LVAD under steady and pulsatile operating conditions. At baseline flow rates of 3 and 5 L/min, the rotor speed was modulated sinusoidally at 0.5 Hz with amplitudes of 10% and 20% of the mean speed of 3,000 rpm. Pressure head and flow rate were measured simultaneously. High-speed two-dimensional particle image velocimetry was used to characterize the internal flow and estimate in-plane WSS near the outlet. The measured pressure head and flow rate formed clockwise hysteresis loops under all four pulsatile operating conditions. Doubling the modulation amplitude increased the loop area nearly fourfold at both flow rates. The measured pressure head led the flow rate by approximately 161 to 164 degrees. Although the time-averaged velocity fields changed little with speed modulation, the instantaneous velocity distributions differed between rotor acceleration and deceleration. At 10% modulation, the flow pulsatility indices at 3 and 5 L/min were similar (21.4% and 20.6%, respectively), whereas the WSS pulsatility index along the outlet wall increased from 22.5% to 55.5%. Along the casing adjacent to the rotor, WSS magnitude was higher, but its pulsatility was less sensitive to flow rate. These findings suggest that flow pulsatility alone may not adequately characterize local WSS variations during rotor speed modulation.

## 1 Introduction

Heart failure (HF) affects approximately 64 million people worldwide [1]. In left-sided heart failure, impaired pumping by the left ventricle can reduce systemic perfusion [2]. Heart transplantation remains the gold-standard treatment, but it is limited by donor scarcity [3]. As a promising alternative, left ventricular assist devices (LVADs) can provide long-term support or serve as a bridge to transplantation. However, severe complications such as thrombosis, bleeding, and stroke are still common for current-generation LVADs, which often have a centrifugal design with magnetically levitated rotors to reduce blood trauma [4,5]. To reduce thrombosis associated with flow stasis, rotor-speed modulation has been introduced to improve blood washout. For example, the HeartMate 3 (Abbott, Abbott Park, IL, USA) varies the rotor speed by ±2,000 rpm every 2 s [6]. Computational fluid dynamics (CFD) simulations have shown that this rotor-speed modulation can improve washout in the near-wall regions [7].

Another potential benefit of LVAD speed modulation is synchronization with the native heartbeat [8]. Even in patients with end-stage heart failure, the left ventricle may retain some capacity to eject blood through the native aortic valve [2]. At a fixed pump speed, however, the aortic valve may remain closed if left ventricular pressure fails to exceed aortic pressure during systole. Persistent valve closure may promote blood stasis in the aortic root and increase the risk of thrombosis [9]. In vivo animal experiments have shown that timing speed changes to specific phases of the cardiac cycle can facilitate aortic valve opening [10]. More importantly, speed modulation can generate artificial pulses that presumably increase end-organ perfusion [11]. Lower pulsatility during continuous-flow LVAD support has also been associated with a higher risk of gastrointestinal bleeding [12]. Experiments have shown that when pump speed modulation is synchronized with the native heartbeat in a counterpulsation mode, greater left ventricular volume unloading can be achieved than with asynchronous modulation [11].

However, challenges remain in synchronizing LVAD performance with native heartbeats. For a centrifugal LVAD operating under steady conditions at a fixed speed, the pressure head is uniquely determined by the inflow rate, i.e., it follows a fixed performance curve. On the other hand, under time-varying conditions, pressure and flow may respond differently to changes in rotor speed, resulting in hysteresis [13,14], making performance predictions difficult. Moreover, there are phase lags among rotor speed, pressure, and flow, posing challenges for synchronizing with the flow from the native heart, since the controller can only vary rotor speed. Therefore, an effective synchronization strategy relies on a better understanding of the phase lag.

Within the pump, varying rotor speed creates a dynamic flow condition, producing spatial and temporal changes in the local flow and shear environment. Two-dimensional phase-locked particle image velocimetry (PIV) measurements [15] showed that even at similar instantaneous flow rates, the flow structures differed between the acceleration and deceleration phases. In particular, flow separation was more pronounced during deceleration, whereas the flow remained more attached during acceleration. Changes in rotor speed and flow rate also affect the shear stress [16–18]. CFD simulations of the HeartMate 3 showed that rotor-speed modulation induced rapid fluctuations in wall shear stress (WSS), which may help dislodge deposits from blood-contacting surfaces [19]. However, there are concerns that these dynamic flow conditions might contribute to increased hemolysis. One experimental study using a centrifugal blood pump found a significant increase in hemolysis when the rotor speed was varied over a wide range [20]. A similar increase in the hemolysis index was predicted in a CFD study of a different pump operating under a sinusoidal speed profile [21]. Contrary to these findings, other in vitro blood-loop experiments using centrifugal LVADs found no statistically significant increase in hemolysis compared with constant-speed operation [22,23]. Taken together, detailed measurements within LVADs under pulsatile conditions could help us better understand these dynamic flow conditions.

The present study investigates the performance and the flow within a centrifugal LVAD under steady and pulsatile conditions. At a design speed of 3,000 rpm, we operated the rotor following a sinusoidal waveform with a period of 2 s and amplitudes of 10% and 20%. Two nominal flow rates, 3 and 5 L/min, were tested. Performance testing reveals how pressure and flow respond to changes in rotor speed. High-speed two-dimensional (2D) PIV was used to examine changes in local flow structure and WSS in a plane near the pump outlet. These data establish how global hydraulics and local flow conditions respond to pulsatile operating conditions within an LVAD, providing important insights for the design of next-generation devices with speed modulation.

# 2 Methods

## 2.1 LVAD geometry

The centrifugal LVAD model used in this study was adapted from a pump with a fully magnetically levitated rotor (Fig. 1). In the original design, the rotor is suspended in its axial direction using two pairs of magnets. The pair on the side away from the inlet is an electromagnet coupled with Hall sensors to detect rotor direction. The pulling axial force provides active suspension, while radial stability is achieved passively. The active magnet has an additional set of windings that provides a rotating magnetic field which drives the rotor. This design differs from the radial suspension of a HeartMate 3 rotor and has the potential to increase the rotor diameter while reducing the operating speed to about 3,000 rpm. Details of the maglev drive design can be found in e.g., [24,25]. The rotor was optimized for the lowest hemolysis index using computational fluid dynamics with a power-law-based hemolysis model [26] under operating conditions of 5 L/min and 90 mmHg head rise. The optimization primarily focused on the leading- and trailing-edge angles, yielding 30 and 70 degrees, respectively. However, since the maglev drive is non-transparent and blocks optical access, we opted to use a ¼ inch shaft and a BLDC motor (TBLY172S, Anaheim Automation) to drive the rotor during all hydraulic and PIV measurements. The shaft connects to the bottom of the rotor and blocks the opening there. The speed of the rotor is modulated by an MDC100 motor controller (Anaheim Automation, USA) through a custom program. The BLDC motor operates under closed-loop control with Hall-sensor feedback for accurate speed control.

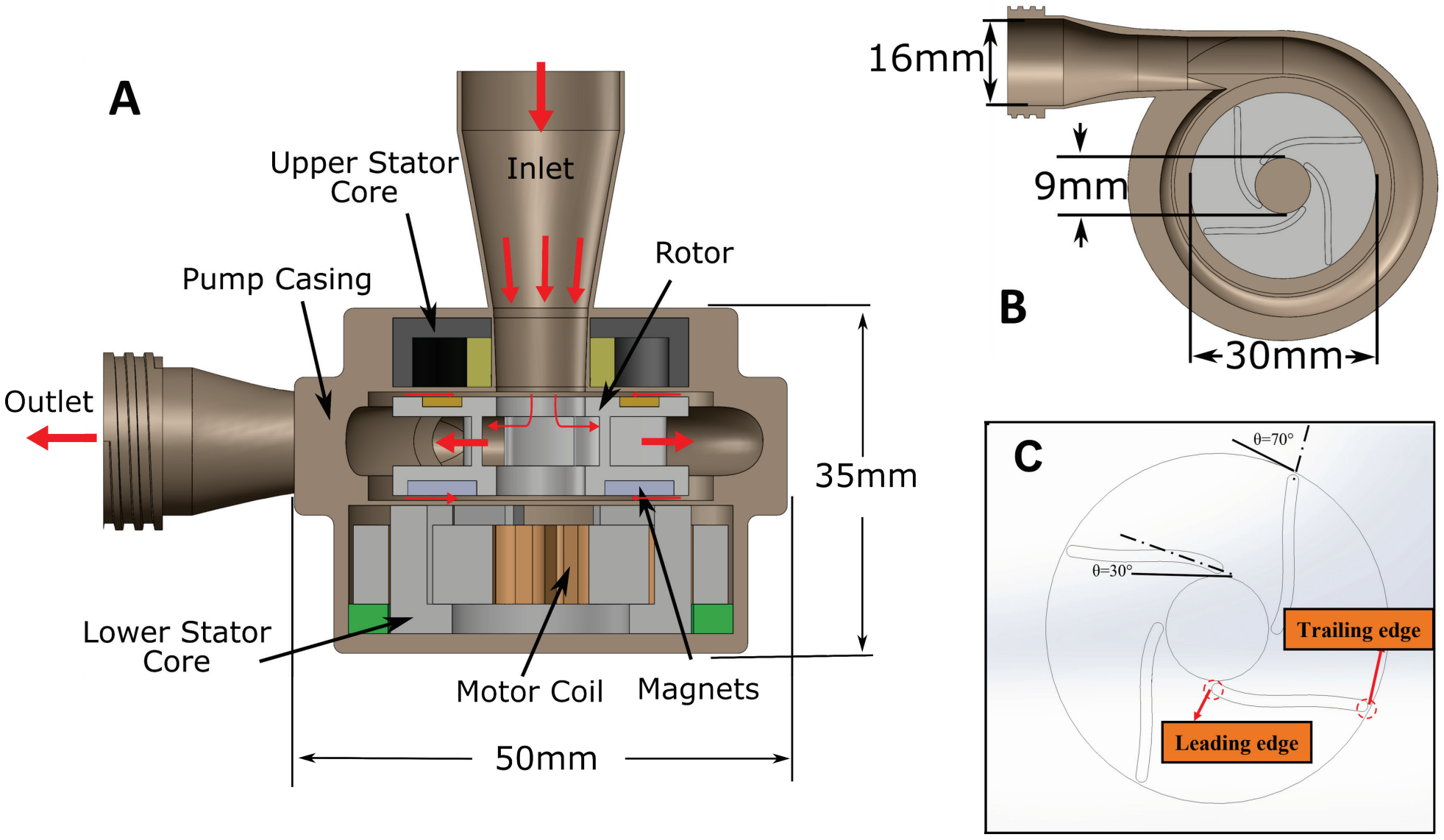

**Figure 1:** Geometry and the drive system of the maglev centrifugal LVAD with rotor configuration: (A) cross-sectional view of the pump and drive, (B) cross-sectional view of the rotor and casing, and (C) the tested rotor geometry with a leading-edge angle of 30° and a trailing-edge angle of 70°

## 2.2 Experimental flow-loop setup and data acquisition

The schematic of the flow-loop setup and instrumentation is shown in Fig. 2. The volumetric flow rate was measured by a Hall-sensor turbine flow meter (GR-201, GREDIA, China), and the pressure difference between the inlet and the outlet was monitored using a differential pressure transducer (629C, Dwyer Instruments, LLC, USA). Pressure and flow rate signals were acquired using a LabJack T4 data acquisition device (LabJack Corporation, Lakewood, CO, USA) at 200Hz per channel. For each operating condition, the downstream resistance was adjusted to achieve the prescribed flow rate. The steady tests were performed at the design rotational speed of 3,000 rpm and at 3,600 rpm. The pulsatile conditions were imposed by sinusoidal rotor-speed modulation while the downstream resistance remained unchanged. The prescribed rotational-speed waveform was defined as

$$N(t) = N_0 + A \sin(2\pi f t) \tag{1}$$

where $N_0$ is the mean rotational speed of 3,000 rpm, $A$ is the modulation amplitude, and $f$ is the frequency. Two rotor-speed modulation levels were investigated: 3,000 ± 300 rpm (10%) and 3,000 ± 600 rpm (20%). A modulation frequency of 0.5 Hz was selected to mimic the repetition frequency of the HeartMate 3 artificial pulse mode, corresponding to one speed modulation period every 2 s [27]. The experiments were conducted at two nominal flow rates of 3 and 5 L/min. The pressure head and flow rate were phase-averaged over 30 cycles. Across all conditions and phase bins, the largest 95% confidence interval half-width was approximately 3.1% of the corresponding phase mean. The flow rate and pressure head pulsatility indices were defined as

$$PI_Q = \frac{Q_{max} - Q_{min}}{Q_{mean}} \tag{2}$$

and

$$PI_H = \frac{H_{max}-H_{min}}{H_{mean}} \tag{3}$$

respectively.

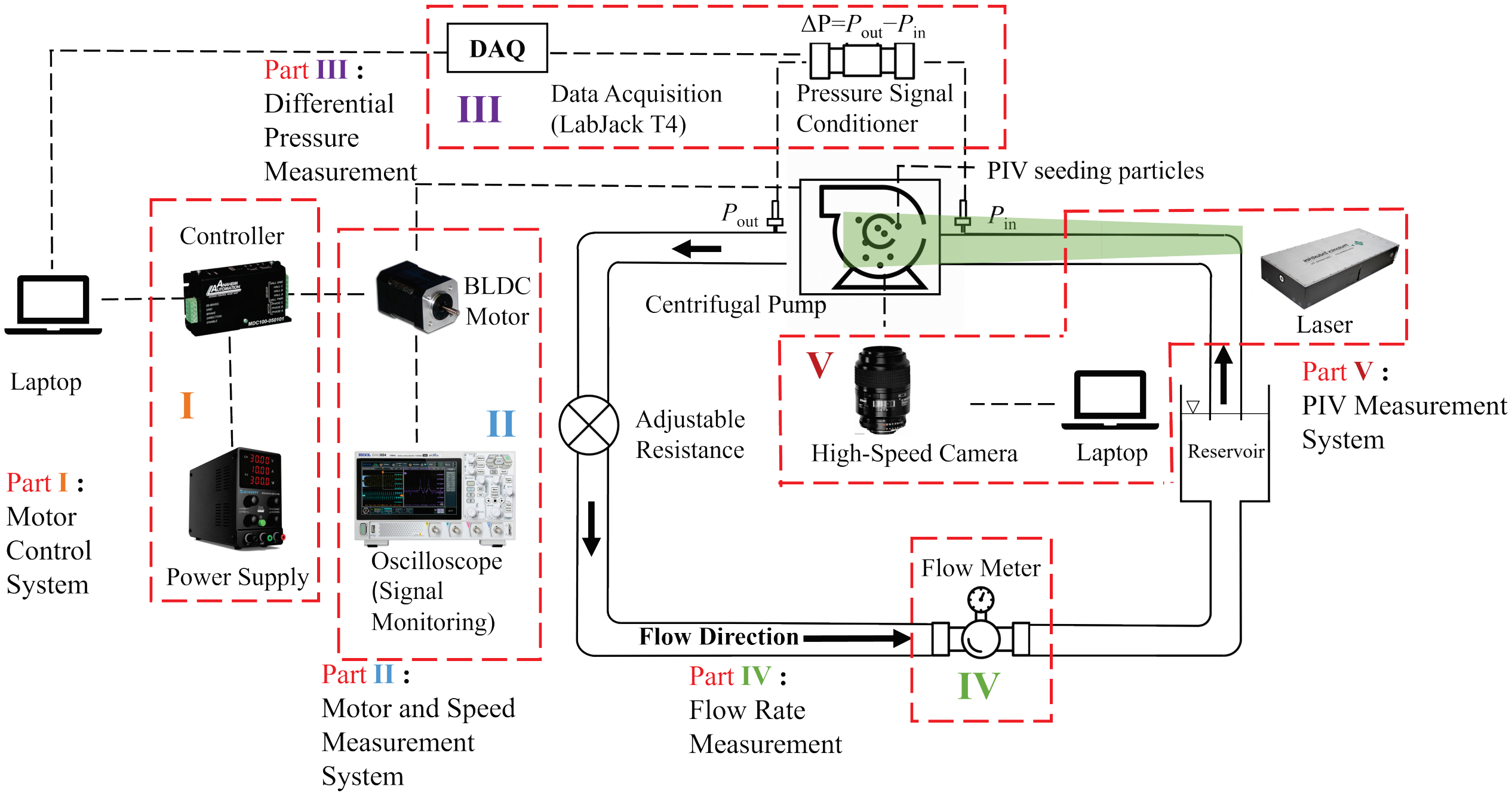

**Figure 2:** Schematic of the experimental flow loop and PIV system, including the motor control system, data acquisition system, centrifugal LVAD, flow meter, pressure transducer, reservoir, laser, and high-speed camera.

## 2.3 Two-Dimensional PIV Measurements and Image Processing

The two-dimensional PIV configuration is also shown in Fig. 2, which consists of a dual-head high-speed Nd: YLF laser (DM2-527, Photonics Industries International, Inc., USA), a delay generator (525-6C, Berkeley Nucleonics, CA, USA), and a high-speed camera (Photron FASTCAM Nova S12). The pump casing was machined from transparent acrylic to provide optical access for flow visualization. To minimize optical distortion while matching the kinematic viscosity of blood, the Newtonian working fluid is a mixture consisting of water (28.96 wt%), glycerin (24.92 wt%), and ammonium thiocyanate (46.12 wt%) [28]. Under the experimental conditions, it had a refractive index of approximately 1.49, matching that of the acrylic. It also has a kinematic viscosity of approximately 3.5 cSt and a density of 1.09 kg/L, which closely match those of blood.

The 2D PIV data were acquired in the outlet portion of the pump (Fig. 3). The thin laser sheet of approximately 1mm thickness is positioned close to the center of the rotor. The PMMA tracing particles are fluorescent (PMMA-RhB-10, Dantec Dynamics, Denmark), and particle images were recorded by a 105 mm f/2.8D AF Micro-Nikkor lens (Nikon, Japan) through a long-pass filter (550nm cut-off, Thorlabs, USA) to minimize the unwanted reflections. The imaging system was spatially calibrated using a known geometric dimension within the measurement plane.

The particle images were recorded at 8,000 frames/s, which corresponds to about 40 frames per blade passage. The onboard memory limited the high-speed camera recording to 5.5s, which corresponded to approximately 2.7 modulation cycles at 0.5Hz. The images were first pre-processed to enhance the contrast, and a binary geometry mask was then applied to exclude the rotor blades and casing. Cross-correlation was performed using an in-house PIV code with advanced features that include multipass processing, window deformation, and sub-pixel interpolation using parabolic or Gaussian functions. The PIV data were obtained using interrogation windows of 128 × 128, 64 × 64, and 32 × 32 pixels with 50% overlap for the final pass, resulting in a vector spacing of 0.4435 mm. The results have been validated against the open-source PIV Lab [29].

WSS was estimated at two locations, Region A at the outlet and Region B close to the cutwater (Fig. 3a). To exclude vectors whose interrogation windows could intersect the solid boundary, an additional wall clearance criterion was applied. Let $\mathrm{n} = (n_x, n_y)$ denote the local unit wall-normal vector and $W_x$ and $\mathrm{W}_y$ denote the physical dimensions of the interrogation window in the two image directions. The minimum required wall-normal distance between a vector center and the wall was defined as

$$d_{\text{clear}} = |n_x| \frac{W_x}{2} + |n_y| \frac{W_y}{2} \tag{4}$$

Only vectors that were located within the connected fluid domain and whose wall-normal distance satisfied $d_w \geq d_{\text{clear}}$ were retained for WSS estimation.

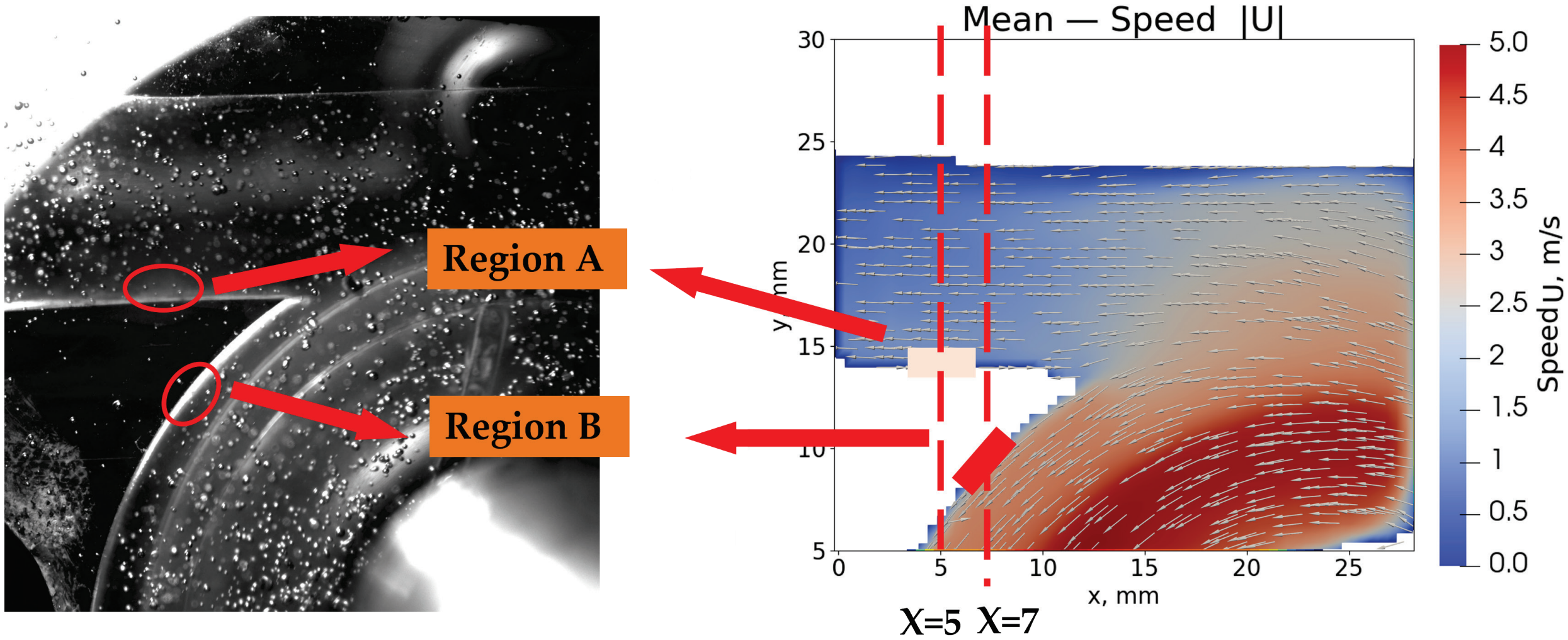

**Figure 3:** PIV field of view and the definition of the wall regions used for WSS estimation indicated by (left) an experimental image visualized by bubbles and (right) a sample mean velocity field. Region A was defined along the stationary outlet wall approximately 5 mm downstream of the cutwater, whereas Region B was defined along the stationary casing wall adjacent to the rotor-tip clearance.

After excluding the near-wall vectors, WSS was estimated from the near-wall velocity gradient calculated from PIV measurements [30,31]. Briefly, for each frame, the measured velocity was projected onto the local wall-tangential direction. Within each selected wall-normal strip, the valid tangential velocity samples were fitted to a quadratic profile with zero velocity at the wall

$$u_{\mathrm{t}}(n) = an + bn^2 \tag{5}$$

where $n$ is the wall-normal distance. The in-plane WSS component was estimated as

$$\tau_{\mathrm{w}} = \mu \left. \frac{du_{\mathrm{t}}}{dn} \right|_{n=0} = \mu a \tag{6}$$

where $\mu$ is the dynamic viscosity of the working fluid. To reduce the influence of anomalous vectors, residuals were first calculated from an initial quadratic fit. Samples with absolute residuals greater than five times the median absolute deviation of the residuals were excluded, and the profile was refitted using the remaining samples. Fits with insufficient valid near-wall velocity samples were also excluded. The fitting distance is 2.2mm over the wall and sensitivity to the wall-normal fitting distance was evaluated over the adequately resolved range of 2.0–2.6 mm. Relative to the nominal 2.2 mm setting, the cycle-mean WSS varied by no more than 8% across the measurement locations. The WSS is reported as the magnitude of the estimated in-plane component $|\tau_w|$.

The framewise WSS-magnitude signal was smoothed using a 401-sample third-order Savitzky–Golay filter. Based on the 0.25-ms interval between successive velocity fields, the filter window corresponded to approximately 0.1 s. The smoothed WSS values were processed using the same phase-aligned ensemble-averaging procedure based on the two complete modulation cycles. The WSS pulsatility index was defined by

$$PI\tau = \frac{|\tau_w|_{max} - |\tau_w|_{min}}{|\tau_w|_{mean}} \tag{7}$$

In addition, cycle-to-cycle repeatability was assessed using the coefficient of variation of the cycle-mean WSS across the retained complete cycles.

# 3 Results

## 3.1 Steady and Pulsatile Hydraulic Characteristics

The steady head rise–flow rate (H–Q) curves measured at 3,000 and 3,600 rpm are shown in Fig. 4. The pump produces around 90mmHg of head rise at 5L/min when operating at 3,000 rpm, satisfying the design goal. At both rotor speeds, the pressure head decreases only slightly as the flow rate increases from 3 to 6L/min.

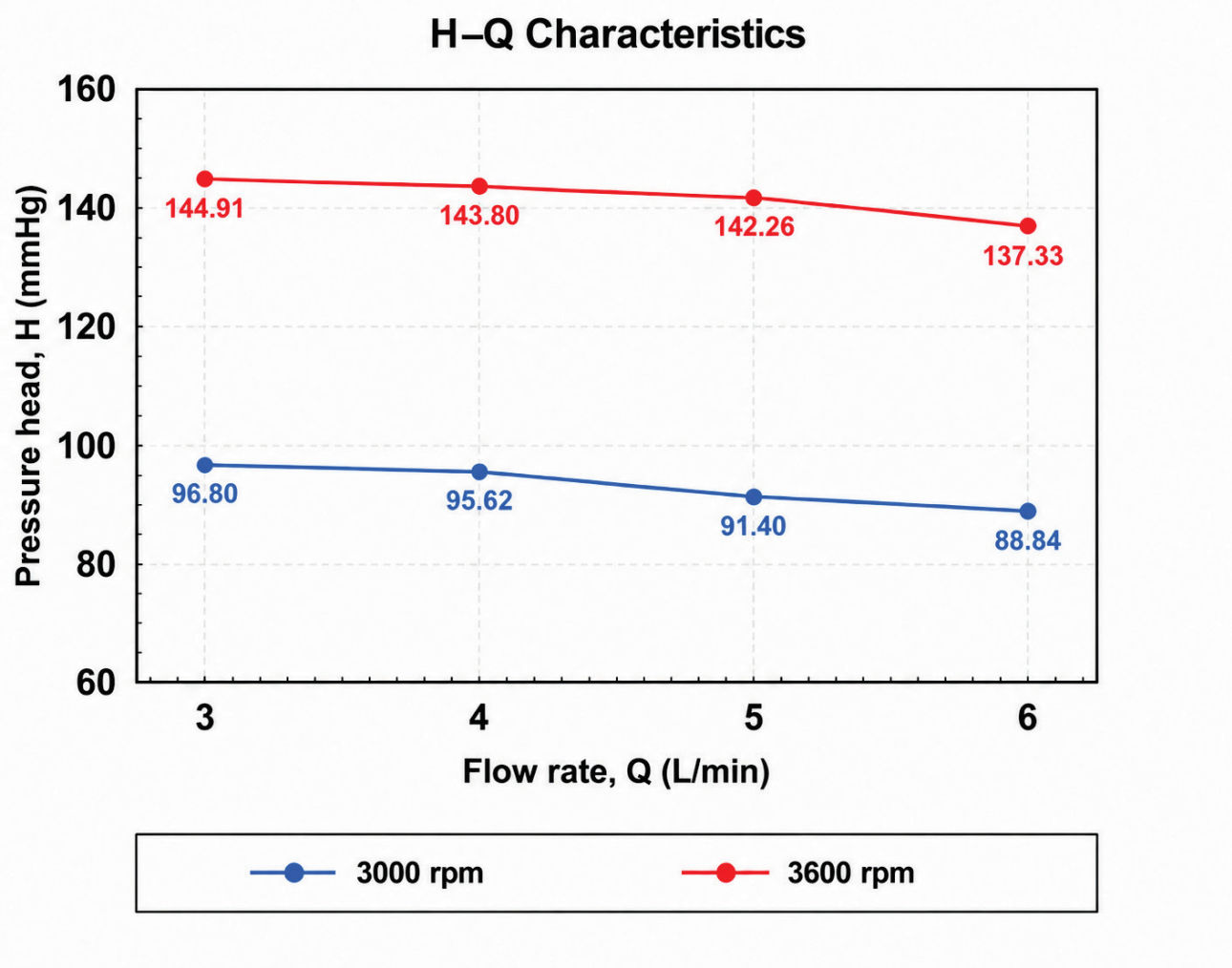

**Figure 4:** Experimental steady-state H–Q characteristics at rotor speeds of 3,000 and 3,600 rpm.

When the pump operates in a pulsatile condition at 3,000 rpm, its performance can no longer be represented by a curve. Instead, the performance can be characterized by corresponding H–Q hysteresis loops, as shown in Fig. 5. For all operating conditions, the deceleration phase occupied the upper-left portion of the loop (dashed lines), whereas the acceleration phase occupied the lower-right portion (solid lines), resulting in a clockwise trajectory. Each pressure rise now corresponds to two different flow rates, while at a given flow rate, the pressure head was usually higher during deceleration than during acceleration.

To quantify the unsteady effect under the pulsatile working conditions, the H–Q hysteresis loop area was calculated as

$$A_{\text{loop}} = \left| \oint H \, dQ \right| \tag{8}$$

The H–Q loop area was reported in mmHg·L/min. For each test condition, over 30 complete cycles were analyzed. As shown in Fig. 5, the hysteresis-loop area increased substantially with increasing rotor-speed modulation. At 3 L/min, the loop area increased from 5.31 mmHg·L/min at 10% modulation to 20.95 mmHg·L/min at 20% modulation, a 3.95-fold increase. At 5 L/min, the corresponding loop area increased from 8.87 mmHg·L/min to 35.61 mmHg·L/min, a 4.01-fold increase. For the same modulation level, the loop area was also larger at 5 L/min than at 3 L/min.

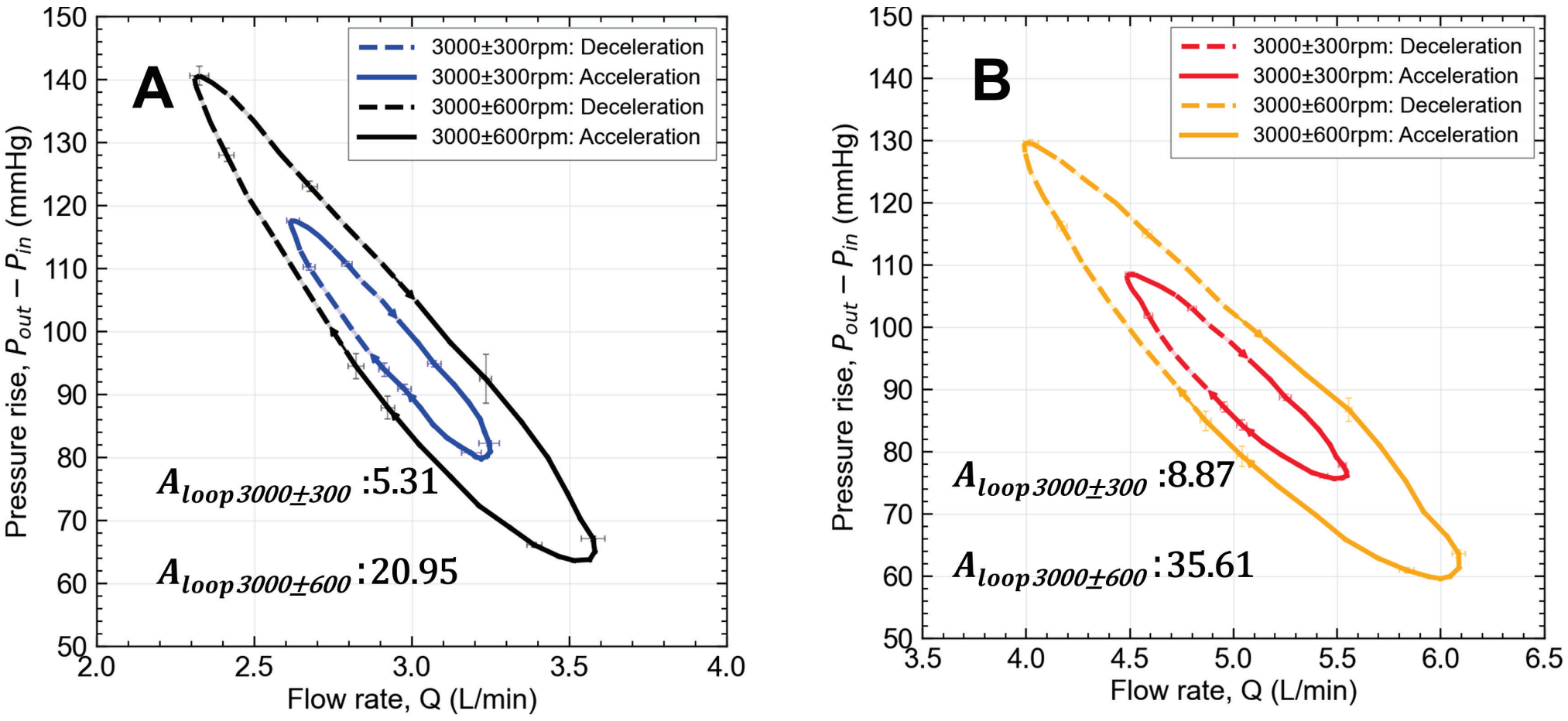

**Figure 5.** H–Q hysteresis loops at 3,000rpm and base flow rates of (A) 3 L/min and (B) 5 L/min under 10% and 20% rotor-speed modulation. Acceleration and deceleration branches are distinguished by line style. The corresponding loop areas are also indicated.

## 3.2 Phase responses to pulsatile working conditions

To illustrate the phase response of pressure and flow to pulsatile working conditions, a synchronized time history of rotor speed, pressure head, and flow rate for all four tested pulsatile conditions is shown in Fig. 6 (A), while phase-averaged data are shown in Fig. 6(B). For the flow rate response to varying RPM, there is clearly a phase lag between the two, i.e., the maximum flow rate does not occur at the same time as the maximum RPM. Although the pressure head and flow rate show an inverse relationship, the phase difference is not 180°. The fluctuations in both flow rate and pressure increase with the amplitude of speed modulation. These effects can be quantified by the pulsatility indices defined in Eqns (2) and (3), and tabulated in Table 1. The pulsatility index for flow and pressure at 5L/min and 10% rotor speed variation are 20.6% and 35.3%, respectively. Doubling the rotor pulsatility to 20%, the pulsatility index for flow and pressure almost doubled to 40.9% and 74.1%, respectively. The flow rate has a lesser effect on the pulsatility index. As the flow rate increases from 3 to 5 L/min at 10% speed modulation, $\mathrm{PI}_Q$ changes from 21.4% to 20.6%, while $\mathrm{PI}_H$ varies from 37.8% to 35.3%.

**Table 1:** Pulsatility indices of flow rate and pressure head

| Working Condition | $\mathbf{PI_Q}$ | $\mathbf{PI_H}$ |
| --- | --- | --- |
| 3L/min 3000±300rpm (10%) | **21.4%** | **37.8%** |
| 3L/min 3000±600rpm (20%) | **42.2%** | **75.1%** |
| 5L/min 3000±300rpm (10%) | **20.6%** | **35.3%** |
| 5L/min 3000±600rpm (20%) | **40.9%** | **74.1%** |

The phase response between flow and pressure is shown in Fig. 7(A) for all cases after normalizing their amplitudes. It is shown that the relative timing of the two signals was similar under all four operating conditions. The phase difference between the pressure-head and flow-rate signals was subsequently determined using circular cross-correlation of the normalized phase-averaged signals. The lag was defined as the pressure-head lag relative to the flow-rate signal. Negative values therefore indicated that the pressure-head signal led the flow-rate signal. As shown in Fig. 7(B), the pressure-head signal led the flow-rate signal by approximately 160° (0.89–0.91 s for 2s period), with only small differences across the tested baseline flow rates and modulation amplitudes. This consistency indicates that increasing the modulation amplitude primarily increased the magnitude of the hydraulic oscillations without substantially altering the relative timing of the two signals.

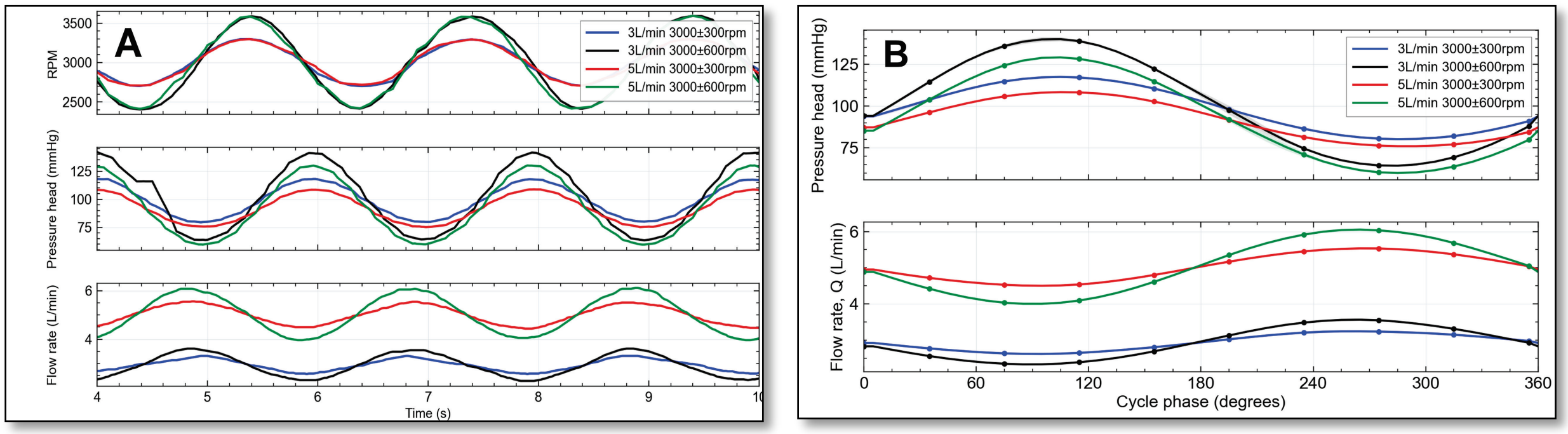

**Figure 6:** Pulsatile hydraulic response at baseline flow rates of 3 and 5 L/min with 10% and 20% rotor-speed modulation. (A) Time histories of rotational speed, pressure head, and flow rate. (B) Phase-averaged pressure head and flow rate over one modulation cycle**.**

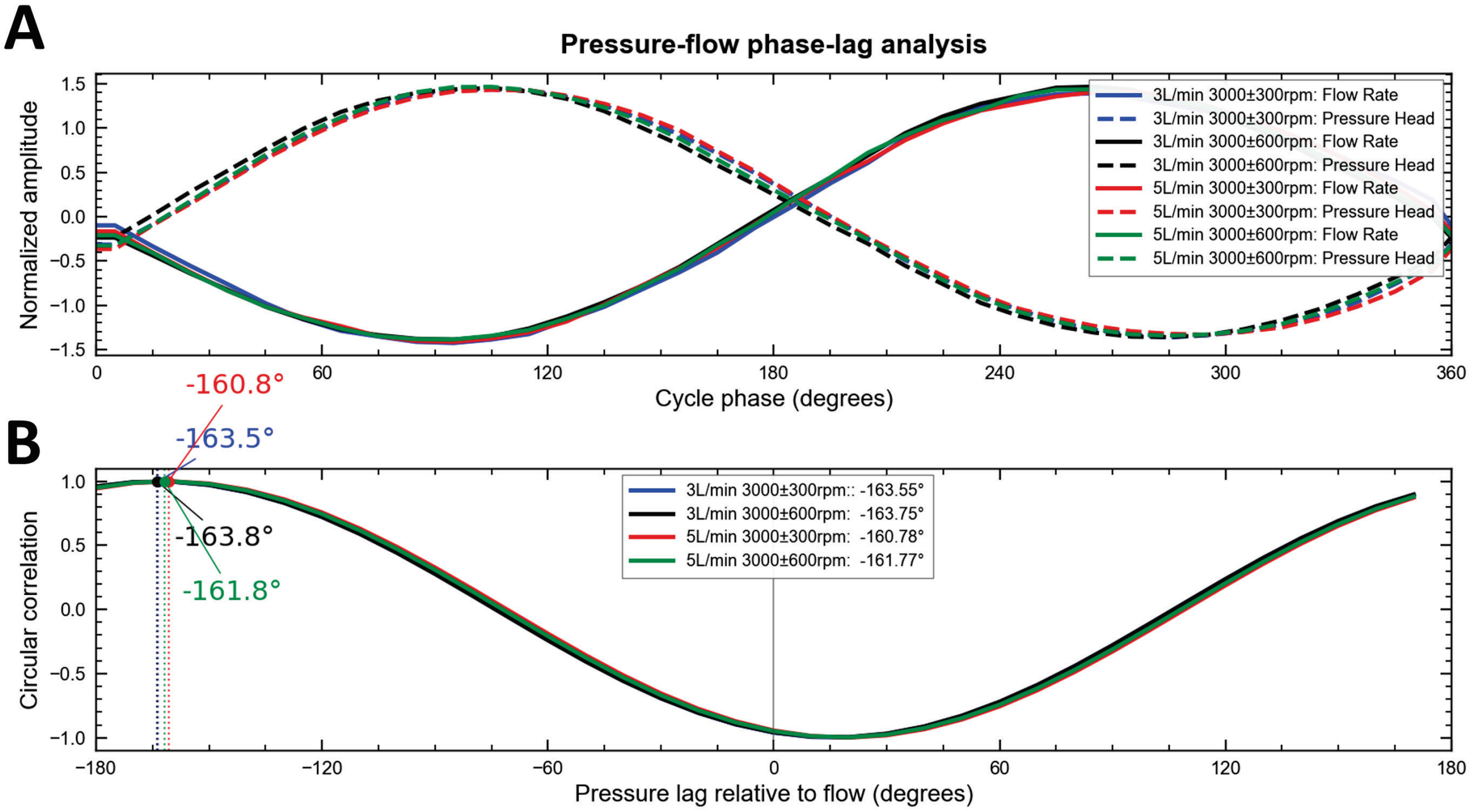

**Figure 7:** Phase relationship between pressure head and flow rate under the four pulsatile operating conditions. (A) Normalized phase-averaged pressure-head and flow-rate signals over one modulation cycle. (B) Circular cross-correlation used to quantify the phase difference between the recorded pressure-head and flow-rate signals. Negative pressure-lag values indicate that the pressure-head signal led the flow-rate signal.

### 3.3 Flow Visualization with Two-Dimensional PIV

The 2D PIV was conducted under steady and pulsatile operating conditions, and the results are shown in Fig. 8. The ensemble-averaged (time-averaged) velocity fields, computed from all valid instantaneous velocity fields acquired during the PIV recording, are shown in Fig. 8(A). The first row corresponds to the 3 L/min baseline flow rate, whereas the second row corresponds to 5 L/min. As shown by the ensemble-averaged data, the differences between different pulsatility for the same flow rate are almost negligible. For different flow rates, the outlet velocity is significantly higher for 5L/min cases, but the flow is similar in the rotor passage due to the same operating speeds. Across all cases, no recirculation is apparent around the cutwater or at the outlet in the time-averaged fields.

The instantaneous outlet velocity was sampled along a line located about 5 mm downstream of the cutwater, and results are shown in Figs. 8 (B&C). For each data point, the velocity magnitude was spatially averaged over the PIV vectors along this line, and the resulting line-averaged velocities were subsequently averaged at corresponding phase positions to obtain the phase-dependent outlet-velocity responses. For both flow rates, the outlet velocity fluctuation increases with the rotor-speed amplitude, consistent with the volumetric flow-rate results. For 5L/min case and at 10% speed variations, the velocity fluctuated from about 2 m/s to 1.55m/s with a mean of 1.75 m/s, corresponding to a pulsatility index of 25.7%, close to that measured from the volumetric flow rate.

Two representative instantaneous velocity fields at 5 L/min and 20% speed modulation that show the phase-dependent differences near the outlet are shown in Fig. 8(D). The acceleration and deceleration frames were selected at nearly identical estimated rotor speeds and blade angles. The two frames showed distinct velocity distributions near the outlet. During the acceleration phase, the outlet flow was slower than during the deceleration phase, consistent with the apparent phase lag between rotor speed and outlet flow. More importantly, the deceleration-phase flow field showed signs of separation along the upper outlet wall. This observation indicates that the instantaneous flow behavior can differ substantially from the time-averaged field and may create local flow conditions affecting thrombogenicity and hemolysis. These effects were not evaluated in the present study and warrant further investigation.

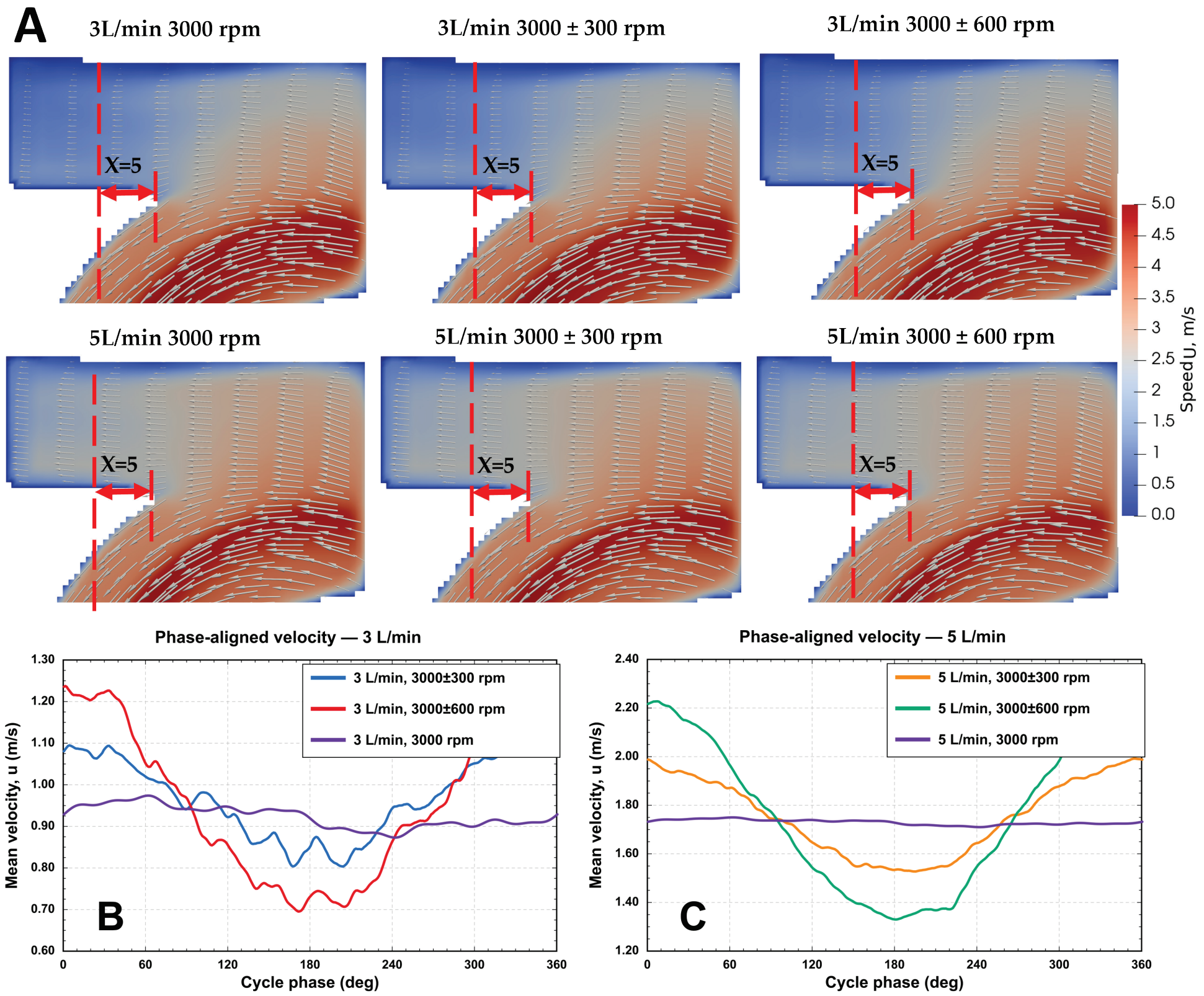

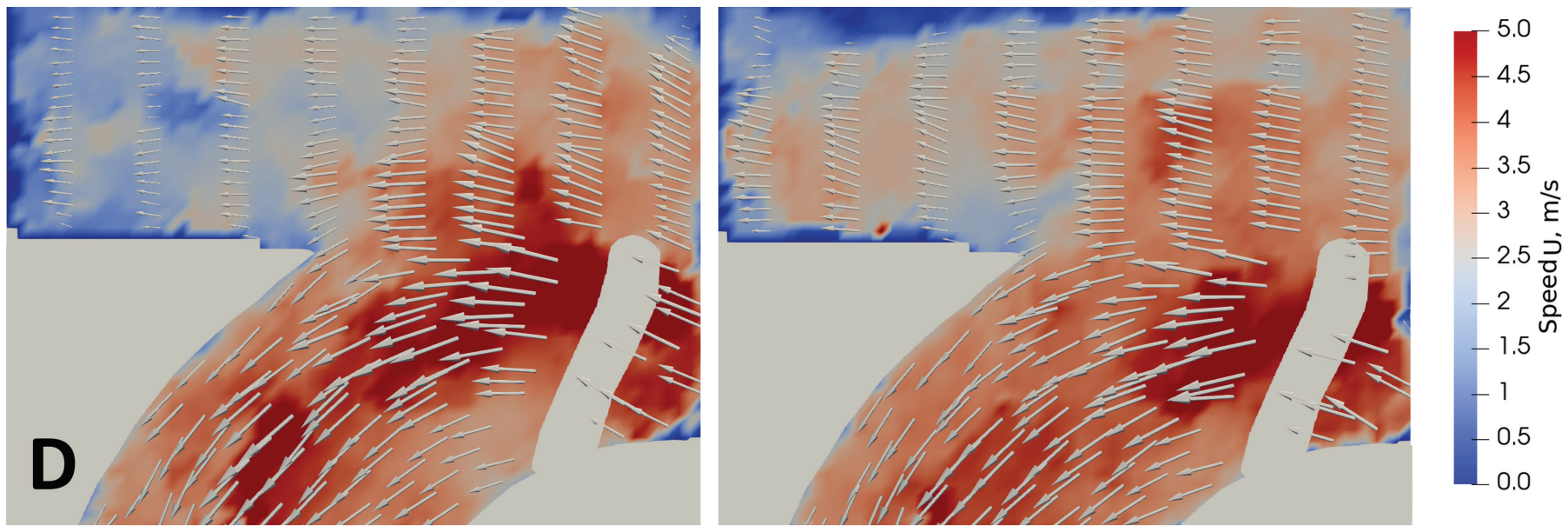

**Figure 8:** Internal velocity characteristics under steady and pulsatile operating conditions. (A) Time-averaged velocity fields calculated from all valid instantaneous velocity fields acquired during the 5.46-s recording at baseline flow rates of 3 and 5 L/min under steady operation and 10% and 20% rotor-speed modulation. (B&C) Phase-averaged outlet velocity for all tested cases after phase alignment. (D) Instantaneous velocity fields at 5 L/min during the acceleration (left) and deceleration (right) phases of 20% rotor-speed modulation. The two frames were selected at nearly identical rotor speeds and blade angles.

### 3.4 Wall Shear Stress Characterization

To characterize the near-wall flow behavior, the estimated WSS magnitude was examined in two representative regions. As indicated in Fig. 3, Region A was located along the stationary outlet wall approximately 5 mm downstream of the cutwater, and Region B was located along the stationary casing wall adjacent to the rotor-tip clearance. The phase-averaged WSS exhibited consistently good cycle-to-cycle repeatability across all operating conditions, with variations of less than 2% in both regions. For WSS at the same flow rates, Region B exhibits consistently higher values compared with Region A, regardless of pulsatility. At 10% modulation and 3L/min Fig. 9(A), the estimated WSS magnitude ranged from 6.74 to 8.46 Pa in Region A and from 14.47 to 18.29 Pa in Region B, corresponding to pulsatility indices of 22.53% and 23.28%, respectively. These pulsatility indices are close to those of the flow rates. However, at 20% modulation and 3L/min, the corresponding ranges were 5.23–9.11 Pa and 12.85–20.35 Pa, while the pulsatility indices increased to 51.85% and 45.22%, respectively. Those numbers are slightly higher compared with those for the flow rates.

The WSS pulsatility for the 5 L/min baseline flow rate shows a slightly different trend. First, Region A exhibits a considerably higher pulsatility index compared with Region B. At 10% modulation, the pulsatility index in Region A is 55.54%, much higher compared with 27.23% in Region B, and both are higher than the flow pulsatility. The larger increase in Region A suggests a possible nonlinear relationship between rotor-speed modulation amplitude and WSS pulsatility at this flow rate.

To assess the overall viscous shear within the measured region that varied over the pulsation cycle, the in-plane principal shear stress (PSS) defined as

$$\text{PSS} = \mu \sqrt{\left(\frac{\partial u}{\partial x} - \frac{\partial v}{\partial y}\right)^2 + \left(\frac{\partial u}{\partial y} + \frac{\partial v}{\partial x}\right)^2} \tag{9}$$

was calculated from the PIV velocity gradients using the central differences method. Points were excluded if the final interrogation windows overlapped the solid region defined by the mask. For each frame, the PSS was calculated by averaging over the remaining measured points, including those near the wall. At both flow rates, the spatial mean PSS varied more over the cycle with 20% rotor-speed modulation than with 10% modulation. The 3 L/min case with 20% modulation reached the highest spatial mean PSS.

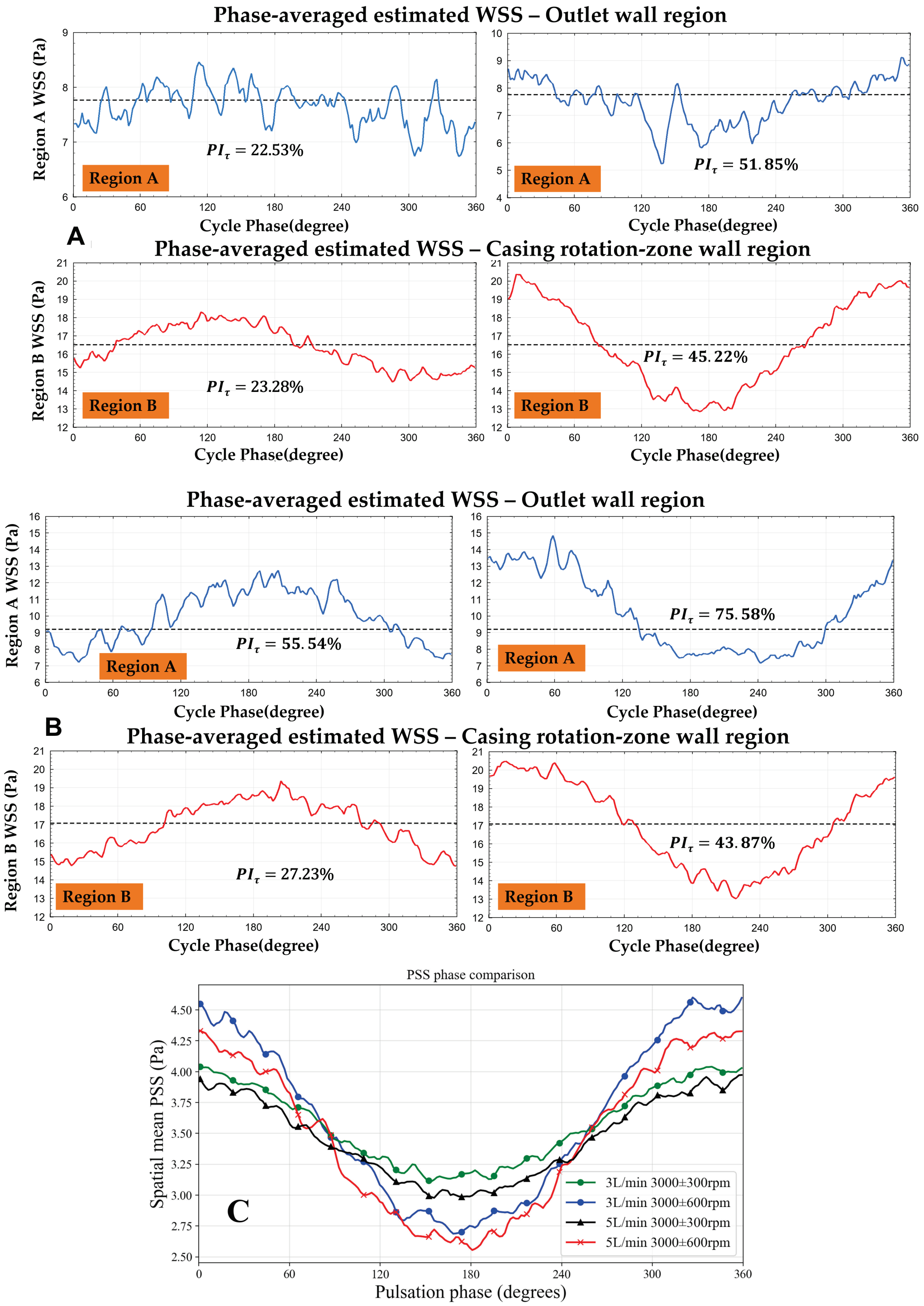

**Figure 9:** Phase-aligned ensemble-averaged estimated WSS magnitude in Regions A and B at baseline flow rates of (A) 3 L/min and (B) 5 L/min. The left and right columns correspond to 10% and 20% rotor-speed modulation, respectively. The WSS pulsatility index $\mathbf{PI}\boldsymbol{\tau}$ was calculated from each phase-aligned ensemble-averaged WSS-magnitude response. Dashed horizontal lines indicate the corresponding time-averaged values under steady operation. (C) Phase-aligned spatial mean PSS over the pulsation cycle at different flow rates and pulsatilities**.**

# 4 Discussion

This experimental study examined how rotor-speed modulation affects the hydraulic performance and internal flow of a centrifugal LVAD. For a given rotor-speed modulation amplitude, the pulsatility indices of pressure head and flow rate were similar at 3 and 5 L/min (Table 1). However, the WSS estimated from PIV along the outlet wall was considerably more pulsatile at 5 L/min than at 3 L/min. Along the casing adjacent to the rotor, the WSS magnitude was higher, but its pulsatility was less sensitive to flow rate (Fig. 9).

Under all four pulsatile operating conditions, the measured pressure head and flow rate formed clockwise H–Q loops (Fig. 5). At a given instantaneous flow rate, the measured pressure head was higher during rotor deceleration than during rotor acceleration. Jahren et al. [32] observed clockwise, counterclockwise, and figure-eight loops as the timing of the pump speed modulation was varied relative to ventricular contraction. In the present study, the flow loop did not include an active ventricle, and the downstream resistance was held constant during speed modulation at each baseline flow rate. The measured loops therefore describe the response of the pump and flow loop to speed modulation in the absence of ventricular pulsation. Doubling the rotor speed modulation amplitude from 10% to 20% increased the H–Q loop area by a factor of 3.95 at 3 L/min and 4.01 at 5 L/min. This increase can be understood from the pressure and flow waveforms in Fig. 6. For sinusoidal variations in pressure head and flow rate, the area enclosed by the loop is $\pi HQ|\sin \varphi|$, where $H$ and $Q$ are the respective amplitudes and $\varphi$ is the phase difference between the two signals. At both flow rates, doubling the speed modulation amplitude approximately doubled the amplitudes of both pressure head and flow rate, while their measured phase difference changed by 1° or less (Fig. 7). The product of the two amplitudes would thus account for the nearly fourfold increase in loop area.

The measured phase-averaged pressure head led the flow rate consistently across all conditions by approximately 161°–164° (Fig. 7). This consistent phase difference indicates that, when designing a control strategy to synchronize the LVAD with the pressure and flow in the native heart, a fixed time offset could be applied to the control signal. It should be noted that the measured phase difference may include a contribution from the finite dynamic response of the pressure-measurement system. Nevertheless, because identical instrumentation and signal-processing procedures were used at the same modulation frequency, the results provide a consistent basis for comparison among the investigated operating conditions.

Detailed flow fields around the cutwater were obtained by high-speed 2D PIV for all cases. Although time-averaged velocity fields near the outlet changed little with speed modulation (Fig. 8A), the instantaneous fields differed even at nearly the same rotor speed and blade position (Fig. 8D). At 5 L/min and 20% modulation, the outlet velocity was higher in the frame acquired during rotor deceleration, but a low-velocity region was apparent along the upper outlet wall, indicating possible flow recirculation during the deceleration phase. Day and McDaniel [33] observed recirculation and stagnation during portions of the cardiac cycle in a centrifugal blood pump. At matched flow rates and rotor speeds, Shu et al. [15] found that flow deceleration favored separation in the outlet diffuser. These consistent observations indicate that the instantaneous flow fields can differ substantially from the mean and require further examination to assess the risk of flow recirculation.

The response of the outflow velocity to rotor speed modulation was evaluated 5 mm downstream of the cutwater. The outlet velocity at 3 L/min exhibited more short-time fluctuations than at 5 L/min (Figs. 8B and 8C). Previous PIV studies have shown that operating away from the design flow rate can lead to separated or recirculating flow in centrifugal pumps [31,34]. With only two complete modulation cycles available for phase averaging, it is difficult to determine how much of the short-time variation at 3 L/min recurred at the same phase of each cycle.

The PIV measurements allowed the comparisons of outlet velocity and WSS at the same downstream location. At 5 L/min and 10% modulation, the pulsatility index of the line-averaged velocity magnitude 5 mm downstream of the cutwater was 25.7% (Fig. 8C), less than half that of the WSS along the adjacent wall (Region A). The WSS depends on the wall-normal gradient of the tangential velocity. A redistribution of velocity across the outlet during the modulation cycle could therefore change this gradient appreciably while having little effect on the line average velocity. Along the casing adjacent to the rotor (Region B), WSS pulsatility was less sensitive to flow rate. At 20% modulation, the WSS pulsatility indices at 3 and 5 L/min were 45.2% and 43.9% in Region B, compared with 51.9% and 75.6% in Region A. Previous studies have shown that casing shear stress increases with rotor speed and that high shear stresses occur in the blade-tip clearance [17,35]. Since the rotor-tip speed varied over the same range at both flow rates, blade motion may have contributed to the similarity in WSS pulsatility in Region B.

The distinction between absolute and relative variations in WSS is apparent at 3 L/min and 10% modulation. The peak-to-peak variation in WSS was more than twice as large in Region B as in Region A (3.82 vs. 1.72 Pa). Since the cycle-mean WSS was also approximately twice as large in Region B, the corresponding pulsatility indices were nearly identical (23.3% vs. 22.5%). At 20% modulation, increasing the flow rate from 3 to 5 L/min increased outlet-wall WSS pulsatility, even as the peak spatially averaged in-plane principal shear stress decreased (Fig. 9C).

In our experiments, 10% speed modulation at 5 L/min produced nearly the same outlet-wall WSS pulsatility as 20% modulation at 3 L/min (55.5% vs. 51.9%), although the flow pulsatility index was approximately half as large (20.6% vs. 42.2%). In simulations of the HeartMate 3, Fang et al. [7] found that the artificial pulse improved near-wall washout despite little change in the volume of fluid required to wash out 95% of the pump. Further local residence time measurements would help determine whether the two conditions with similar WSS pulsatility also produce comparable washout along the outlet wall. Results suggest that local WSS should be evaluated over the intended flowrate range when selecting the modulation amplitude.

# 5 Limitations

This study used 2D PIV to track the internal flow continuously during rotor-speed modulation. However, the onboard memory of the high-speed camera limited each recording to approximately 5.5 s. At a modulation frequency of 0.5 Hz, only two complete cycles were available for phase averaging. Repeated phase-locked measurements were not performed, and turbulence quantities such as turbulent kinetic energy were not evaluated. The PIV measurements were limited to a single plane near the pump outlet, and thus only the in-plane component of WSS was estimated. The WSS estimates also depend on the spatial resolution of the PIV measurements, the determination of the wall location, and the fitting distance used to estimate the near-wall velocity gradient. As a result, the WSS results are interpreted primarily through comparisons among operating conditions, wall regions, and cycle phases. Finally, the shaft used to drive the rotor blocked the opening at the bottom of the rotor and may have altered the secondary flow within the pump. The experiments were performed using a rigid acrylic pump model and a Newtonian blood analog. The flow loop did not reproduce ventricular contraction or physiological vascular compliance. The effects of speed modulation on blood washout and hemolysis were not evaluated directly.

# 6 Conclusion

The present experimental study characterized the hydraulic and internal flow structure of a centrifugal left ventricular assist device under steady and pulsatile operating conditions. The LVAD was designed to accommodate an axial maglev drive system, and the rotor was optimized using computational fluid dynamics to minimize hemolysis. The optimized rotor had a blade leading-edge angle of 30° and a trailing-edge angle of 70°. Steady-state performance tests show that the LVAD produces 90 mmHg of pressure at 5 L/min when operating at 3,000rpm.

Rotor-speed modulation at two different amplitudes was subsequently introduced to study the transient effects. The measured pressure head and flow rate formed clockwise H–Q hysteresis loops under all four pulsatile operating conditions. Increasing the amplitude of rotor-speed modulation from 10% to 20% increased the loop area nearly fourfold at both baseline flow rates. These results indicate that a steady H–Q curve alone cannot describe the hydraulic response of the LVAD during rotor-speed modulation. Phase measurements showed a consistent delay between the pressure-head and flow-rate signals, providing important information for designing a future synchronization controller with the native heartbeat.

Two-dimensional high-speed PIV was used to quantify the flow field and wall shear stress near the LVAD outlet. Although the time-averaged velocity showed little difference between steady and pulsatile operation, variations in outlet velocity over the modulation cycle increased with the modulation amplitude. The estimated in-plane WSS was generally higher in the rotor–casing region, whereas WSS pulsatility along the outlet wall was more sensitive to changes in baseline flow rate and modulation amplitude. At 10% rotor-speed modulation, the flow pulsatility index was similar at 3 and 5 L/min (21.4% and 20.6%, respectively). Over the same range, the WSS pulsatility index along the outlet wall more than doubled, from 22.5% to 55.5%. These findings suggest that flow pulsatility alone may not reflect the extent to which local WSS varies during rotor-speed modulation.

**Acknowledgment:** This work was primarily funded by U.S. Army Medical Research’s CDMRP (HT94252310663). Partial tuition support for Huo, S. and Shi, Z. was provided by Additional Ventures’ Single Ventricle Research Fund (SVRF).

# References

1. Shahim B, Kapelios CJ, Savarese G, Lund LH. Global Public Health Burden of Heart Failure: An Updated Review. Card Fail Rev. 2023;9:e11. https://doi.org/10.15420/cfr.2023.05
2. Køber L, Adamo M, Ruwald A-C, Tomasoni D, Anderson LJ, Andersson C, et al. 2026 ESC Guidelines for the management of heart failure. European Heart Journal. 2026;47:5346–457. https://doi.org/10.1093/eurheartj/ehag100
3. Colvin MM, Smith JM, Ahn YS, Lindblad KA, Handarova D, Israni AK, et al. OPTN/SRTR 2023 Annual Data Report: Heart. American Journal of Transplantation. 2025;25:S329–421. https://doi.org/10.1016/j.ajt.2025.01.024
4. Mehra MR, Goldstein DJ, Cleveland JC, Cowger JA, Hall S, Salerno CT, et al. Five-Year Outcomes in Patients With Fully Magnetically Levitated vs Axial-Flow Left Ventricular Assist Devices in the MOMENTUM 3 Randomized Trial. JAMA. 2022;328:1233. https://doi.org/10.1001/jama.2022.16197
5. Schmitto JD, Hanke JS, Rojas SV, Avsar M, Haverich A. First implantation in man of a new magnetically levitated left ventricular assist device (HeartMate III). The Journal of Heart and Lung Transplantation. 2015;34:858–60. https://doi.org/10.1016/j.healun.2015.03.001
6. Peev MP, Salerno CT. HeartMate 3. In: Arabía FA, editor. Mechanical Circulatory Support [Internet]. Cham: Springer International Publishing; 2023 [cited 2026 Dec 2]. p. 1–18. https://doi.org/10.1007/978-3-030-86172-8_9-1
7. Fang P, Du J, Boraschi A, Bozzi S, Redaelli A, Schmid Daners M, et al. Insights Into the Low Rate of In-Pump Thrombosis With the HeartMate 3: Does the Artificial Pulse Improve Washout? Front Cardiovasc Med. 2022;9:775780. https://doi.org/10.3389/fcvm.2022.775780
8. Pirbodaghi T, Weber A, Axiak S, Carrel T, Vandenberghe S. Asymmetric speed modulation of a rotary blood pump affects ventricular unloading. European Journal of Cardio-Thoracic Surgery. 2013;43:383–8. https://doi.org/10.1093/ejcts/ezs299
9. Fried J, Garan AR, Shames S, Masoumi A, Yuzefpolskaya M, Takeda K, et al. Aortic root thrombosis in patients supported with continuous-flow left ventricular assist devices. The Journal of Heart and Lung Transplantation. 2018;37:1425–32. https://doi.org/10.1016/j.healun.2018.07.012
10. Kishimoto Y, Takewa Y, Arakawa M, Umeki A, Ando M, Nishimura T, et al. Development of a novel drive mode to prevent aortic insufficiency during continuous-flow LVAD support by synchronizing rotational speed with heartbeat. J Artif Organs. 2013;16:129–37. https://doi.org/10.1007/s10047-012-0685-x
11. Soucy KG, Giridharan GA, Choi Y, Sobieski MA, Monreal G, Cheng A, et al. Rotary pump speed modulation for generating pulsatile flow and phasic left ventricular volume unloading in a bovine model of chronic ischemic heart failure. The Journal of Heart and Lung Transplantation. 2015;34:122–31. https://doi.org/10.1016/j.healun.2014.09.017
12. Edwards AL, Fitzmorris P, Pamboukian SV, George JF, Wilcox CM, Peter S. Association of Pulsatility with Gastrointestinal Bleeding in a Cohort of HeartMate II Recipients. ASAIO Journal. 2018;64:472–9. https://doi.org/10.1097/MAT.0000000000000766
13. Noor MR, Ho CH, Parker KH, Simon AR, Banner NR, Bowles CT. Investigation of the Characteristics of HeartWare HVAD and Thoratec HeartMate II Under Steady and Pulsatile Flow Conditions. Artificial Organs. 2016;40:549–60. https://doi.org/10.1111/aor.12593
14. Konishi H, Misawa Y, Fuse K, Sohara Y. Pitfalls in the Development of a Rotary Blood Pump Controller. ASAIO Journal. 2001;47:397–400. https://doi.org/10.1097/00002480-200107000-00019
15. Shu F, Vandenberghe S, Antaki JF. The Importance of dQ/dt on the Flow Field in a Turbodynamic Pump With Pulsatile Flow. Artificial Organs. 2009;33:757–62. https://doi.org/10.1111/j.1525-1594.2009.00849.x
16. Chen Z, Jena SK, Giridharan GA, Sobieski MA, Koenig SC, Slaughter MS, et al. Shear stress and blood trauma under constant and pulse-modulated speed CF-VAD operations: CFD analysis of the HVAD. Med Biol Eng Comput. 2019;57:807–18. https://doi.org/10.1007/s11517-018-1922-0

17. Mizunuma H, Nakajima R. Experimental Study on Shear Stress Distributions in a Centrifugal Blood Pump. Artificial Organs. 2007;31:550–9. https://doi.org/10.1111/j.1525-1594.2007.00421.x
18. Mao Z-X, Hanratty TJ. Studies of the wall shear stress in a turbulent pulsating pipe flow. J Fluid Mech. 1986;170:545–64. https://doi.org/10.1017/S0022112086001015
19. Wiegmann L, Thamsen B, De Zélicourt D, Granegger M, Boës S, Schmid Daners M, et al. Fluid Dynamics in the HeartMate 3: Influence of the Artificial Pulse Feature and Residual Cardiac Pulsation. Artificial Organs. 2019;43:363–76. https://doi.org/10.1111/aor.13346
20. Tayama E, Niimi Y, Takami Y, Ohashi Y, Ohtsuka G, Glueck JA, et al. Hemolysis Test of a Centrifugal Pump in a Pulsatile Mode: The Effect of Pulse Rate and RPM Variance. Artificial Organs. 1997;21:1284–7. https://doi.org/10.1111/j.1525-1594.1997.tb00489.x
21. Wang Y, Shen P, Zheng M, Fu P, Liu L, Wang J, et al. Influence of Impeller Speed Patterns on Hemodynamic Characteristics and Hemolysis of the Blood Pump. Applied Sciences. 2019;9:4689. https://doi.org/10.3390/app9214689
22. Kishimoto S, Date K, Arakawa M, Takewa Y, Nishimura T, Tsukiya T, et al. Influence of a novel electrocardiogram-synchronized rotational-speed-change system of an implantable continuous-flow left ventricular assist device (EVAHEART) on hemolytic performance. J Artif Organs. 2014;17:373–7. https://doi.org/10.1007/s10047-014-0787-8
23. Horobin JT, Simmonds MJ, Nandakumar D, Gregory SD, Tansley G, Pauls JP, et al. Speed Modulation of the HeartWare HVAD to Assess In Vitro Hemocompatibility of Pulsatile and Continuous Flow Regimes in a Rotary Blood Pump. Artificial Organs. 2018;42:879–90. https://doi.org/10.1111/aor.13142
24. Kurita N, Asama J, Tedesco V, Maddin E, Wang Y, Adachi I. Suspension Force Ripple Reduction Control of a Magnetically Levitated Axial Gap Bearingless Motor. 2025 IEEE International Electric Machines & Drives Conference (IEMDC) [Internet]. Houston, TX, USA: IEEE; 2025 [cited 2026 Dec 25]. p. 1228–31. https://doi.org/10.1109/IEMDC60492.2025.11061052
25. Kurita N, Maddin E, V VT, Tran P, Chan CHH, Adachi I, et al. Static and Dynamic Evaluation of an Axial Magnetically Levitated Motor for a Centrifugal Left Ventricular Assist Device. 2025 47th Annual International Conference of the IEEE Engineering in Medicine and Biology Society (EMBC) [Internet]. Copenhagen, Denmark: IEEE; 2025 [cited 2026 Dec 25]. p. 1–6. https://doi.org/10.1109/EMBC58623.2025.11253047
26. Yu H, Engel S, Janiga G, Thévenin D. A review of hemolysis prediction models for computational fluid dynamics. Artificial organs. Wiley Online Library; 2017;41:603–21.
27. Thoratec Corporation. HeartMate 3 Left Ventricular Assist System: Instructions for Use. Pleasanton, CA, USA: Thoratec Corporation; 2020 Dec. Report No.: 100176253.A.
28. Wright SF, Zadrazil I, Markides CN. A review of solid–fluid selection options for optical-based measurements in single-phase liquid, two-phase liquid–liquid and multiphase solid–liquid flows. Exp Fluids. 2017;58:108. https://doi.org/10.1007/s00348-017-2386-y
29. Thielicke W, Sonntag R. Particle Image Velocimetry for MATLAB: Accuracy and enhanced algorithms in PIVlab. JORS. 2021;9:12. https://doi.org/10.5334/jors.334
30. Ha H, Hwang D, Choi W-R, Baek J, Lee SJ. Fluid-Dynamic Optimal Design of Helical Vascular Graft for Stenotic Disturbed Flow. Carlos Del Alamo J, editor. PLoS ONE. 2014;9:e111047. https://doi.org/10.1371/journal.pone.0111047
31. Day SW, McDaniel JC. PIV Measurements of Flow in a Centrifugal Blood Pump: Steady Flow. Journal of Biomechanical Engineering. 2005;127:244–53. https://doi.org/10.1115/1.1865189
32. Jahren SE, Ochsner G, Shu F, Amacher R, Antaki JF, Vandenberghe S. Analysis of Pressure Head-Flow Loops of Pulsatile Rotodynamic Blood Pumps: Analysis of HQ Loops. Artificial Organs. 2014;38:316–26. https://doi.org/10.1111/aor.12139
33. Day SW, McDaniel JC. PIV Measurements of Flow in a Centrifugal Blood Pump: Time-Varying Flow. Journal of Biomechanical Engineering. 2005;127:254–63. https://doi.org/10.1115/1.1865190

34. Zhang N, Gao B, Li Z, Ni D, Jiang Q. Unsteady flow structure and its evolution in a low specific speed centrifugal pump measured by PIV. Experimental Thermal and Fluid Science. 2018;97:133–44. https://doi.org/10.1016/j.expthermflusci.2018.04.013
35. Antaki JF, Diao C-G, Shu F-J, Wu J-C, Zhao R, Kameneva MV. Microhaemodynamics within the blade tip clearance of a centrifugal turbodynamic blood pump. Proc Inst Mech Eng H. 2008;222:573–81. https://doi.org/10.1243/09544119JEIM352